\documentclass[aps,prl,reprint,superscriptaddress,amsmath,amssymb,longbibliography,raggedbottom]{revtex4-2}
\usepackage[T1]{fontenc}
\usepackage{bm}
\usepackage{xcolor}
\usepackage{graphicx}
\usepackage[hidelinks]{hyperref}
\begin{document}

\title{Self-binding of rapidly rotating molecular Bose--Einstein condensates}
\author{Qi Gu}
\email{qigu@hunnu.edu.cn}
\affiliation{Key Laboratory of Low-Dimensional Quantum Structures and Quantum Control of Ministry of Education,
Department of Physics and Synergetic Innovation Center for Quantum Effects and Applications,
Hunan Normal University, Changsha 410081, China}
\affiliation{Hunan Research Center of the Basic Discipline for Quantum Effects and Quantum Technologies, Hunan Normal University, Changsha 410081, China}
\date{\today}

\begin{abstract}
We study rapidly rotating molecular Bose--Einstein condensates in the lowest Landau level.
Tunable microwave-dressed interactions give rise to distinct vortex lattice phases and, in particular, support self-bound vortex lattices and a self-bound squeezed single band.
This self-binding occurs when the effective interaction along the bound directions is negative at zero momentum yet increases with momentum.
Unlike states stabilized by kinetic energy or quantum fluctuations, these self-bound states have an equilibrium size independent of particle number $N$.
In the self-bound vortex lattices, reducing $N$ therefore lowers the filling factor linearly at fixed cloud size and vortex number, offering a controllable route from the mean-field toward the strongly correlated bosonic quantum Hall regime.
\end{abstract}
\maketitle

\paragraph{Introduction.}
Rapidly rotating Bose--Einstein condensates give direct access to bosonic quantum Hall physics~\cite{Ho2001,Cooper2001,Schweikhard2004,Cooper2008,Fetter2009}.
In the mean-field regime, these condensates exhibit rich phenomena, including structural transitions of vortex lattices~\cite{MuellerHo2002,Kasamatsu2003,Cooper2005,Zhang2005,YiPu2006,Cai2018,Klaus2022}, geometric squeezing~\cite{Fletcher2021}, and spontaneous crystallization~\cite{Mukherjee2022}.
Extending macroscopic rotating Bose gases from this regime into strongly correlated quantum Hall states remains a long-standing goal~\cite{Cooper2001,Cooper2008,Fetter2009}.
Entering that regime requires lowering the filling factor $\nu$, the ratio of particle density to vortex density.
In a harmonic trap, as particle number $N$ is reduced to lower $\nu$, the cloud shrinks and the vortex number decreases, while as the rotation rate $\Omega$ approaches the radial trap frequency $\omega$, centrifugal forces cancel the radial confinement.
Near $\Omega=\omega$, a repulsive condensate expands indefinitely, so realizing a finite cloud has relied on quartic or hard-wall traps~\cite{Fetter2001,Bretin2004,Macaluso2017,Yao2024} or beyond-mean-field stabilization~\cite{GuCui2023,Yogurt2023}.
Reaching low filling factors while maintaining a stable macroscopic cloud therefore remains a key challenge.

Recent experiments with microwave-shielded NaCs and NaRb molecules have realized long-lived Bose--Einstein condensates~\cite{Bigagli2024,Shi2026}, self-bound droplets~\cite{Zhang2026,Shi2026}, and rotational control via a spinning microwave polarization ellipse~\cite{Kwak2026}.
Microwave dressing generates a repulsive shielding core along with tunable in-plane isotropic and anisotropic dipolar interactions~\cite{Deng2023,Karman2025,Deng2025}.
The resulting strong, momentum-dependent quasi-2D interactions provide a natural setting for investigating mean-field self-binding at critical rotation.

\begin{figure}[t]
\centering
\includegraphics[width=\columnwidth]{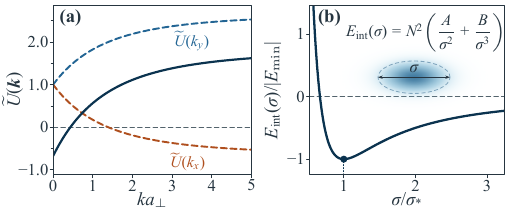}
\caption{(a) Quasi-2D interaction $\widetilde U(\bm k)$ in units of the contact coupling for isotropic (solid) and anisotropic (dashed) dipolar couplings, with radial oscillator length $a_\perp$.
(b) Self-binding mechanism.
For an envelope of width $\sigma$, the density spectrum $\tilde n(\bm k)$ is concentrated at $k\lesssim1/\sigma$ in $E_\mathrm{int}\propto\int d^2k\,\widetilde U_\mathrm{eff}(\bm k)|\tilde n(\bm k)|^2$.
The effective interaction $\widetilde U_\mathrm{eff}(\bm k)\simeq\widetilde U_\mathrm{eff}(0)+ck$ with $\widetilde U_\mathrm{eff}(0)<0$ and $c>0$ gives $A<0$ and $B>0$, resulting in a minimum $E_{\min}<0$ at $\sigma_\ast$.
}
\label{fig:mechanism}
\end{figure}

Here we study rapidly rotating microwave-dressed molecular condensates in the lowest Landau level (LLL).
This system exhibits structural transitions among distinct vortex lattices, together with self-bound vortex lattices and, at stronger anisotropy, a self-bound squeezed single band.
At critical rotation, all single-particle states in the LLL are degenerate, then the momentum dependence of the two-body interaction alone governs the equilibrium state.
When the effective interaction along the bound directions is negative at zero momentum yet increases with momentum, as the cloud contracts to size $\sigma$, the Fourier spectrum of its envelope broadens to wave vectors $k\sim1/\sigma$, raising the interaction energy and maintaining an equilibrium size [Fig.~\ref{fig:mechanism}].
Due to the energy scales as $N^2$, the normalized density profile remains unchanged as $N$ varies.
For the self-bound vortex lattices, the local filling factor is therefore proportional to $N$ at fixed vortex number.
These predictions are directly testable in rotating molecular condensates and open a controlled path toward strongly correlated bosonic quantum Hall states.

\paragraph{Model and LLL formulation.}
We consider $N$ bosonic molecules of mass $M$ in an axisymmetric harmonic trap with radial and axial frequencies $\omega$ and $\omega_z$.
The system rotates at angular frequency $\Omega=\omega$, while the microwave polarization ellipse corotates at the same frequency so that the interaction is static in the rotating frame.
In the rotating frame, the single-particle Hamiltonian $H_0=-\hbar^2\nabla_\perp^2/(2M)+M\omega^2\rho^2/2-\Omega L_z$ takes the constant eigenvalue $\hbar\omega$ in the LLL approximation.
In the axial ground state $\varphi_0(z)=e^{-z^2/(2a_z^2)}/(\pi^{1/4}\sqrt{a_z})$ with $a_z=\sqrt{\hbar/(M\omega_z)}$, the interaction energy is given by
\begin{equation}
E_\mathrm{int}=\frac12\int d^2\rho_1\,d^2\rho_2\,|\Psi(\bm\rho_1)|^2 U(\bm\rho_1-\bm\rho_2)|\Psi(\bm\rho_2)|^2,
\label{eq:interaction-functional}
\end{equation}
where $\Psi(\bm\rho)$ is the in-plane wavefunction normalized to $\int d^2\rho\,|\Psi|^2=N$, and $U(\bm\rho)$ is the quasi-2D interaction obtained by averaging over $|\varphi_0(z)|^2$.

We model the microwave-dressed interaction by the pseudopotential with $s$-wave scattering length $a_s>0$~\cite{XuChen2025,Cardinale2026,Kwak2026},
\begin{equation}
U_\mathrm{3D}(\bm r)\!=\!g\!\left[\delta(\bm r)\!+\!\frac{\varepsilon(3\cos^2\!\vartheta\!-\!1)+\eta\sin^2\!\vartheta\cos2\phi}{r^3}\right],
\label{eq:realinteraction}
\end{equation}
with $g=4\pi\hbar^2a_s/M$ and spherical angles $(\vartheta,\phi)$ measured from the $z$ and $x$ axes.
For $\varepsilon>0$, the in-plane isotropic dipolar term is attractive in the plane and repulsive along $z$, while the anisotropic term ($\eta\ge0$) is repulsive along $x$ and attractive along $y$.
Averaging Eq.~\eqref{eq:realinteraction} over the axial ground state yields the quasi-2D interaction in momentum space~\cite{SM},
\begin{align}
\widetilde U(\bm k)={}&\frac{g}{\sqrt{2\pi}\,a_z}\bigg[1-\frac{8\pi}{3}\varepsilon\nonumber\\
&+(2\pi)^{3/2}ka_z F(ka_z)\left(\varepsilon-\frac{\eta}{3}\cos2\phi_k\right)\bigg],
\label{eq:momentuminteraction}
\end{align}
where $\phi_k$ is the azimuth of $\bm k$ and $F(t)=e^{t^2/2}\operatorname{erfc}(t/\sqrt2)$.

\begin{figure}[tb]
\centering
\includegraphics[width=\columnwidth]{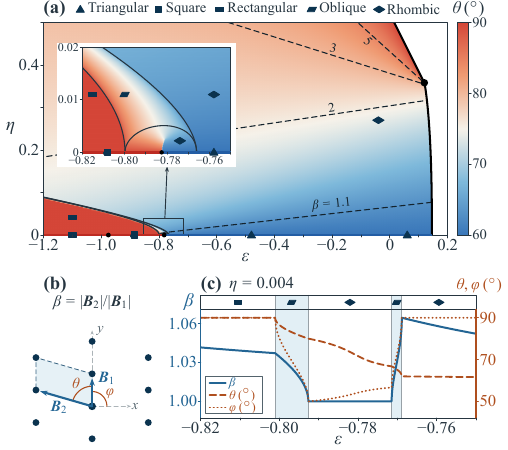}
\caption{Vortex lattice structure at $a_z/a_\perp=0.6$.
(a) Phase diagram showing $\theta$ (color) and contours of constant $\beta$ (dashed).
Black dots along $\eta=0$ denote transitions among rectangular, square, and triangular lattices.
The solid curve separating the colored and white regions is the self-binding boundary, where the black dot locates the junction between the rhombic lattice and $\beta\to\infty$ stripe limits.
(b) Primitive vectors and angle conventions.
(c) Optimal lattice parameters along $\eta=0.004$.}
\label{fig:geometry}
\end{figure}

In the LLL approximation, any wavefunction takes the form $\Psi(w)=f(w)e^{-|w|^2/(2a_\perp^2)}$ with $w=x+iy$ and $a_\perp=\sqrt{\hbar/(M\omega)}$, where $f(w)$ is an analytic function whose zeros correspond to the positions of the vortex cores.
A vortex lattice can be described by the trial wavefunction~\cite{Ho2001,MuellerHo2002}
\begin{equation}
\Psi(w)=\sqrt C\,\vartheta_1(\pi\xi\mid\tau)
e^{\pi\xi^2/(2v)}e^{-|w|^2/(2a_\perp^2)},
\label{eq:theta}
\end{equation}
where $\vartheta_1$ is the Jacobi theta function with modular parameter $\tau=u+iv$ ($v>0$), $\xi=e^{-i\varphi}w/b_1$, and normalization $C$.
Its zeros form a lattice with primitive vectors $\bm B_1$ and $\bm B_2$, characterized by aspect ratio $\beta=|\tau|$, cell angle $\theta=\arg\tau$, orientation $\varphi$ relative to $x$, and unit-cell area $v_c=b_1^2v$ [Fig.~\ref{fig:geometry}(b)], restricted to the reduced domain $|\tau|\ge1$ and $0\le u\le1/2$.
The factor $e^{\pi\xi^2/(2v)}$ ensures that the resulting density is a periodic vortex lattice modulated by a circular Gaussian envelope of width $\sigma$, where $\sigma^{-2}=a_\perp^{-2}-\pi/v_c$.

For a cloud containing many vortices ($\sigma\gg a_\perp$ and $v_c\simeq\pi a_\perp^2$), the density takes the form~\cite{SM}
\begin{equation}
|\Psi(\bm\rho)|^2\simeq\frac{N}{\pi\sigma^2}e^{-\rho^2/\sigma^2}
\sum_{\bm K}\widetilde g_{\bm K}e^{i\bm K\cdot\bm\rho},
\label{eq:densityseries-main}
\end{equation}
where $\bm K=m\bm K_1-n\bm K_2$ are the reciprocal lattice vectors and $\widetilde g_{\bm K}=(-1)^{m+n+mn}e^{-v_cK^2/(8\pi)}$.
Substituting Eq.~\eqref{eq:densityseries-main} into Eq.~\eqref{eq:interaction-functional} yields
\begin{equation}
E_\mathrm{int}\simeq\frac{N^2}{2}\sum_{\bm K}|\widetilde g_{\bm K}|^2
\int\frac{d^2k}{(2\pi)^2}\,\widetilde U(\bm k)e^{-\sigma^2|\bm k-\bm K|^2/2}.
\label{eq:latticeenergy}
\end{equation}
For each $\bm K$ in Eq.~\eqref{eq:latticeenergy}, the integrand is sharply peaked around the reciprocal lattice vector $\bm K$ with width $|\bm k-\bm K|\sim1/\sigma$.
Replacing $\widetilde U(\bm k)$ by $\widetilde U(\bm K)$ gives the leading $O(\sigma^{-2})$ energy, in which the finite reciprocal lattice vectors $|\bm K|\sim a_\perp^{-1}$ determine the vortex lattice structure.
The broadening around the $\bm K\ne0$ peaks contributes only at order $O(\sigma^{-4})$ or higher.
Around $\bm K=0$, the small-$k$ dependence of $\widetilde U(\bm k)$ produces an $O(\sigma^{-3})$ contribution, which is independent of the lattice geometry and supports self-binding.

\paragraph{Vortex lattice structure.}
Keeping the $O(\sigma^{-2})$ term in Eq.~\eqref{eq:latticeenergy} gives the leading-order interaction energy
\begin{equation}
E_\mathrm{int}^{(2)}=\frac{N^2}{4\pi\sigma^2}
\widetilde U_\mathrm{eff}(0),
\label{eq:bulk-geometry}
\end{equation}
where $\widetilde U_\mathrm{eff}(0)=\sum_{\bm K}e^{-a_\perp^2K^2/4}\widetilde U(\bm K)$ is the effective zero-momentum coupling  of the coarse-grained density.
Minimizing $E_\mathrm{int}^{(2)}$ over the cell parameters $(\tau,\varphi)$ yields the phase diagram in Fig.~\ref{fig:geometry}(a).

For in-plane isotropic interactions ($\eta=0$), pure contact repulsion ($\varepsilon=0$) favors a triangular lattice~\cite{Ho2001,MuellerHo2002}.
For in-plane isotropic repulsion ($\varepsilon<0$), $\widetilde U(k)$ decreases with $k$, which lowers the energy for shorter reciprocal vectors and leads to transitions to square and rectangular lattices, consistent with perpendicular dipolar condensates~\cite{Cooper2005,Zhang2005}.
For $\varepsilon>0$, $\widetilde U(k)$ increases with $k$, raising the energy cost of finite-$k$ density modulations so that the triangular lattice remains the ground state.

For $\eta>0$, the lower interaction along $k_x$ favors shorter reciprocal vectors along $k_x$, so over most of the phase diagram the triangular lattice deforms smoothly into a rhombic lattice with its shorter primitive vector $\bm B_1$ along $y$. In the repulsive regime ($\varepsilon\lesssim-0.8$), the interplay between in-plane isotropic repulsion and weak anisotropy leads to an oblique lattice.
As the anisotropy increases, the intervortex spacing $b_1\simeq\sqrt{\pi/\beta}\,a_\perp$ along $y$ decreases.
For $\beta\gtrsim\pi$, adjacent vortex cores overlap along each row, and the rhombic lattice smoothly evolves into density stripes.

As the attractive or anisotropic dipolar interaction strengthens, the minimized interaction energy $E_\mathrm{int}^{(2)}$ decreases to zero and the system enters the self-bound regimes. 
For $\eta<3\varepsilon$, the lattice maintains a finite aspect ratio $\beta$ when the threshold is approached.
For $\eta>3\varepsilon$, $\beta$ tends to infinity, and neighboring density bands separate completely, so self-binding occurs within individual bands along $y$.
The two regimes meet at a universal junction $(\varepsilon,\eta)=[3/(8\pi),9/(8\pi)]$, independent of axial confinement~\cite{SM}.

\paragraph{Self-bound vortex lattices.}
\begin{figure}[t]
\centering
\includegraphics[width=\columnwidth]{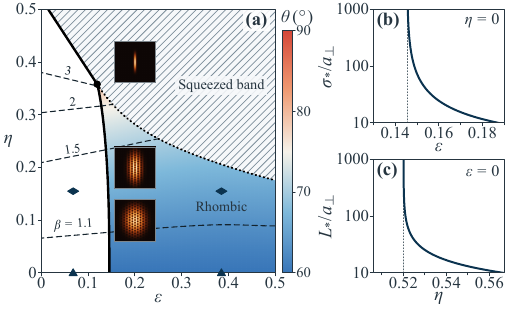}
\caption{Self-binding at $\Omega=\omega$ and $a_z/a_\perp=0.6$.
(a) Phase diagram showing the self-binding boundary (solid), constant-$\beta$ contours (dashed), and the transition (dotted) between the vortex lattice (colored by $\theta$) and the squeezed band (hatched).
Insets show Gross--Pitaevskii equation (GPE) density profiles at $\varepsilon=0.2$ and $\eta=0.1,0.2,0.4$ from bottom to top~\cite{SM}.
(b) Equilibrium width $\sigma_\ast/a_\perp$ from Eq.~\eqref{eq:radius-minimum-main}.
(c) Equilibrium band length $L_\ast/a_\perp$ from Eq.~\eqref{eq:elongated-energy}.}
\label{fig:binding}
\end{figure}
For $\eta<3\varepsilon$, the self-bound vortex lattice emerges directly from the expanding rhombic lattice.
Including the $O(\sigma^{-3})$ correction from Eq.~\eqref{eq:latticeenergy} gives
\begin{equation}
E_\mathrm{int}\simeq\frac{N^2}{4\pi\sigma^2}\widetilde U_\mathrm{eff}(0)
+\sqrt{\frac{\pi}{8}}\,\frac{N^2 g\varepsilon}{\sigma^3}.
\label{eq:cloud-radius-main}
\end{equation}
The positive $\sigma^{-3}$ term for $\varepsilon>0$ arises from the linear increase of $\widetilde U(\bm k)$ at small $k$.
When $\widetilde U_\mathrm{eff}(0)<0$ and $\varepsilon>0$, this $\sigma^{-3}$ term dominates at small $\sigma$ and stabilizes a self-bound vortex lattice of equilibrium radius $\sigma_\ast$ with $E_\mathrm{int}<0$, realizing the mechanism in Fig.~\ref{fig:mechanism}(b).

For $\eta=0$, the lattice remains triangular across the threshold and $\widetilde U_\mathrm{eff}(0)$ varies linearly in $\varepsilon$, vanishing at $\varepsilon_\mathrm{c}(0)$.
Minimizing Eq.~\eqref{eq:cloud-radius-main} over $\sigma$ gives [Fig.~\ref{fig:binding}(b)]
\begin{equation}
\frac{\sigma_\ast}{a_\perp}
=\frac{3\pi^2 a_z\,\varepsilon_\mathrm{c}(0)}{a_\perp I_\triangle}
\frac{\varepsilon}{\varepsilon-\varepsilon_\mathrm{c}(0)},
\label{eq:radius-minimum-main}
\end{equation}
where $I_\triangle=\sum_{\bm K}e^{-a_\perp^2K^2/4}\simeq1.160$ is the Abrikosov parameter of the triangular lattice, and $\varepsilon_\mathrm{c}(0)=\bigl[8\pi/3-(2\pi)^{3/2}I_\triangle^{-1}\sum_{\bm K\ne0}e^{-a_\perp^2K^2/4}Ka_zF(Ka_z)\bigr]^{-1}$.
For $\eta>0$, the optimal rhombic lattice deforms smoothly as $\varepsilon$ varies across the transition line.
Since $\widetilde U_\mathrm{eff}(0)$ is stationary with respect to the lattice parameters, its minimum still vanishes linearly in $\varepsilon-\varepsilon_\mathrm{c}(\eta)$. Therefore, $\sigma_\ast/a_\perp$ follows the same $[1-\varepsilon_\mathrm{c}(\eta)/\varepsilon]^{-1}$ scaling.

\paragraph{Self-bound squeezed band.}
For $\eta>3\varepsilon$, the expanding stripe array approaches the self-binding threshold by separating into isolated density bands parallel to $y$.
Beyond the threshold, the negative interaction energy is contributed by isolated density bands, whose energy grows quadratically to particle number. Consequently, the system favors a single band containing all particles.
To describe this state, we displace the vortex lattice in Eq.~\eqref{eq:theta} such that a density band is placed at the origin. Equivalently, we replace Jacobi theta function $\vartheta_1$ by $\vartheta_3$~\cite{SM}.
In the limit $\beta\to\infty$ at fixed envelope width $L\equiv\sigma$, all neighboring bands are exponentially suppressed, leaving a single squeezed LLL state~\cite{Fletcher2021,Mukherjee2022,SharmaMueller2022},
\begin{equation}
\Psi(w)=\sqrt{\frac{N}{\pi\sigma_x L}}
\exp\!\left[-\frac{|w|^2}{2a_\perp^2}-\frac12(a_\perp^{-2}-L^{-2})w^2\right],
\label{eq:squeezed-cloud}
\end{equation}
whose density is $|\Psi(x,y)|^2=[N/(\pi\sigma_x L)]e^{-x^2/\sigma_x^2-y^2/L^2}$, with transverse width $\sigma_x$ and longitudinal length $L$ related by $\sigma_x^{-2}+L^{-2}=2a_\perp^{-2}$.
For $L\gg a_\perp$, the squeezed band is frozen in the transverse ground state along $x$ with width $\sigma_x\to a_\perp/\sqrt2$, while carrying macroscopic angular momentum without vortices.
Unlike geometric squeezing in a rotating saddle potential, where this elongated LLL state is prepared dynamically~\cite{Fletcher2021,Mukherjee2022}, here the squeezed band is a static, self-bound state.

Integrating out the frozen degree of freedom along $x$, we obtain the effective quasi-1D interaction $\widetilde U_\mathrm{1D}(k_y)$.
At small $|k_y|$, this interaction is
\begin{equation}
\widetilde U_\mathrm{1D}(k_y)\simeq g_\mathrm{1D}
+g(\varepsilon+\eta)k_y^2\ln\!\left(\frac{1}{a_\perp|k_y|}\right),
\label{eq:u1d-smallky}
\end{equation}
where the zero-momentum coupling $g_\mathrm{1D}\equiv\widetilde U_\mathrm{1D}(0)$ is
\begin{equation}
g_\mathrm{1D}=\frac{g}{a_\perp}\left[
\frac{1-8\pi\varepsilon/3}{\sqrt2\,\pi a_z}
+\frac{4(\varepsilon-\eta/3)}{a_\perp+\sqrt2\,a_z}\right].
\label{eq:line-coupling}
\end{equation}
The interaction energy is then
\begin{equation}
E_\mathrm{int}\simeq\frac{N^2}{\sqrt{8\pi}}\left[
\frac{g_\mathrm{1D}}{L}+\frac{g(\varepsilon+\eta)\ln(L/a_\perp)}{L^3}\right].
\label{eq:elongated-energy}
\end{equation}
For $\eta>3\varepsilon$, the condition $g_\mathrm{1D}=0$ determines the self-binding threshold $\eta_\mathrm{c}(\varepsilon)=3\varepsilon+(3-8\pi\varepsilon)[1+a_\perp/(\sqrt2\,a_z)]/(4\pi)$.
Near the threshold where $g_\mathrm{1D}<0$, as $\eta\to\eta_\mathrm{c}^+$ at fixed $\varepsilon$, the equilibrium length diverges as $L_\ast/a_\perp\propto\sqrt{\ln[1/(\eta-\eta_\mathrm{c})]/(\eta-\eta_\mathrm{c})}$ .

Inside the self-bound regime, as the in-plane anisotropy increases, the intraband attraction along $y$ becomes stronger while the interband attraction weakens. Consequently, as shown in Fig.~\ref{fig:binding}(a), the self-bound vortex lattice undergoes a transition into a self-bound squeezed band, where the transition line is obtained by minimizing Eq.~\eqref{eq:interaction-functional} separately for the states in Eqs.~\eqref{eq:theta} and~\eqref{eq:squeezed-cloud}. 

\paragraph{Filling factor.}
The local filling factor $\nu(\bm\rho)=\pi a_\perp^2\bar n(\bm\rho)$ scales linearly with $N$.
With the Gaussian envelope assumption $\bar n(\bm\rho)=[N/(\pi\sigma_\ast^2)]e^{-\rho^2/\sigma_\ast^2}$ in Eq.~\eqref{eq:densityseries-main},
the filling factor at the cloud center is $\nu_0=Na_\perp^2/\sigma_\ast^2$, following the scaling relation
\begin{equation}
\nu_0\propto N\!\left[\frac{\varepsilon-\varepsilon_\mathrm{c}(\eta)}{\varepsilon}\right]^2.
\label{eq:filling-scaling}
\end{equation}
This scaling contrasts with harmonically trapped condensates ($\nu_0\propto N^{1/2}$), quartically trapped gases ($\nu_0\propto N^{2/3}$), and rotating quantum droplets ($\nu_0\propto N^0$), where the cloud area varies with $N$, leading to a weaker or vanishing $N$ dependence of $\nu_0$.
We note that Eq.~\eqref{eq:filling-scaling} holds in the mean-field LLL regime at critical rotation without any assumption on the envelope shape.
The envelope shape alters only numerical prefactors while preserving the self-binding threshold and scaling exponents.

\begin{figure}[t]
\centering
\includegraphics[width=\columnwidth]{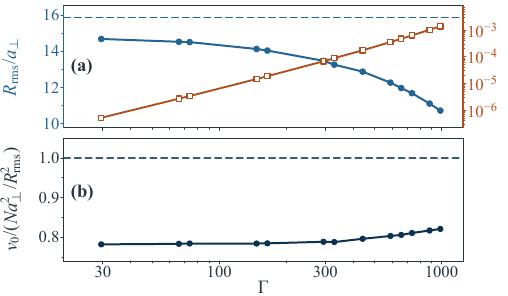}
\caption{GPE results for the self-bound triangular vortex lattice versus $\Gamma=\sqrt{8\pi}Na_s/a_z$ at $\varepsilon=0.1676$, $\eta=0$, $a_z/a_\perp=0.6$, and $\Omega=\omega$.
(a) Rms radius $R_\mathrm{rms}/a_\perp$ (blue circles, left axis) and higher-Landau-level occupation (orange squares, right axis).
(b) Normalized central filling factor $\nu_0/(Na_\perp^2/R_\mathrm{rms}^2)$.
Dashed lines show the variational width from Eq.~\eqref{eq:interaction-functional} and the Gaussian envelope value from Eq.~\eqref{eq:densityseries-main}.}
\label{fig:gpe-scaling}
\end{figure}

To test these predictions beyond the LLL and Gaussian envelope approximations, we solve the quasi-2D GPE~\cite{SM}, which at fixed $(\varepsilon,\eta,a_z/a_\perp)$ depends only on $\Gamma=\sqrt{8\pi}Na_s/a_z$.
Self-binding persists across a wide range of $\Gamma$ with small higher-Landau-level occupation [Fig.~\ref{fig:gpe-scaling}(a)].
As $\Gamma$ increases, $R_\mathrm{rms}$ decreases gradually due to Landau-level mixing, whereas for small $\Gamma$ it approaches the LLL limit slightly below $\sigma_\ast$.
Meanwhile, $\nu_0/(Na_\perp^2/R_\mathrm{rms}^2)$ remains nearly constant around $0.8$ [Fig.~\ref{fig:gpe-scaling}(b)], between unity for a Gaussian envelope and $2/3$ for a Thomas--Fermi envelope, which is due to the nonuniform displacement of vortices, analogous to harmonically trapped vortex lattices~\cite{Watanabe2004}.
Deviations from a Gaussian envelope thus change $\nu_0$ only by a nearly constant factor.
As $N$ decreases, Landau-level mixing becomes weaker and the linear scaling $\nu_0\propto N$ is recovered.

Experimentally, both $\varepsilon$ and $\eta$ can be tuned via microwave detuning and polarization ellipticity~\cite{Karman2025,Kwak2026}. In particular, the parameters in Fig.~\ref{fig:gpe-scaling} are accessible in NaCs condensates under dual microwave shielding~\cite{Karman2025}, where a few thousand molecules in a shallow trap can form self-bound vortex lattices with $\nu_0\sim10$, and lower fillings at smaller $N$.
Since $\Gamma/N\propto a_s\sqrt{M\omega_z}$, lighter molecules such as NaRb~\cite{Shi2026} or weaker axial confinement can further suppress Landau-level mixing at fixed $N$ and extend the regime of linear scaling. With recent advances in rotational control~\cite{Kwak2026}, microwave-dressed molecular condensates provide a promising setting for observing these LLL phases and exploring their evolution toward the strongly correlated quantum Hall regime at low filling factors.

\paragraph{Acknowledgments.}
We thank Hui Zhai, Xiaoling Cui, and Peng Zhang for helpful discussions. This work was supported by the National Natural Science Foundation of China (Grant No. 12604407).

\paragraph{Data availability.}
The data supporting the findings are available from the author upon reasonable request.

\onecolumngrid
\clearpage
\setcounter{equation}{0}
\setcounter{section}{0}
\setcounter{figure}{0}
\renewcommand{\theequation}{S\arabic{equation}}
\renewcommand{\thefigure}{S\arabic{figure}}
\renewcommand{\theHequation}{S.\arabic{equation}}
\renewcommand{\theHfigure}{S.\arabic{figure}}
\begin{center}
\textbf{\large Supplemental Material for\\
``Self-binding of rapidly rotating molecular Bose--Einstein condensates''}
\end{center}
\vspace{6pt}
\twocolumngrid

\section*{Quasi-2D interaction}
In the axial ground state $\varphi_0(z)$, averaging the 3D pseudopotential $U_\mathrm{3D}(\bm r)$ of Eq.~\eqref{eq:realinteraction} over $|\varphi_0(z)|^2$ yields the momentum-space quasi-2D interaction
\begin{equation}
\widetilde U(\bm k)=\int\frac{dk_z}{2\pi}\,e^{-a_z^2k_z^2/2}\widetilde U_\mathrm{3D}(\bm k,k_z),
\label{eq:sm-q2d-ft}
\end{equation}
where $\widetilde U_\mathrm{3D}(\bm k,k_z)$ is the 3D Fourier transform of $U_\mathrm{3D}(\bm r)$. To evaluate $\widetilde U_\mathrm{3D}(\bm k,k_z)$, we introduce $\bm Q=(\bm k,k_z)$ with $Q=\sqrt{k^2+k_z^2}$.
In the 3D Fourier transform of $Y_{2m}(\widehat{\bm r})/r^3$, the angular integral gives $\int d\Omega_{\bm r}\,Y_{2m}(\widehat{\bm r})e^{-i\bm Q\cdot\bm r}=-4\pi j_2(Qr)Y_{2m}(\widehat{\bm Q})$, where $j_l$ denotes the spherical Bessel function of order $l$.
With a short-range cutoff $r_0$, the radial integral yields $\lim_{r_0\to0}\int_{r_0}^{\infty}j_2(Qr)\,dr/r=1/3$, so each $Y_{2m}(\widehat{\bm r})/r^3$ term transforms into $-(4\pi/3)Y_{2m}(\widehat{\bm Q})$. Then we obtain
\begin{equation}
\widetilde U_\mathrm{3D}(\bm k,k_z)=g-\frac{8\pi}{3}g\varepsilon
+\frac{4\pi k^2 g}{k^2+k_z^2}\!\left(\varepsilon-\frac{\eta}{3}\cos2\phi_k\right).
\label{eq:sm-u3d}
\end{equation}
Substituting Eq.~\eqref{eq:sm-u3d} into Eq.~\eqref{eq:sm-q2d-ft} and using $\int[dk_z/(2\pi)]e^{-a_z^2k_z^2/2}k^2/(k^2+k_z^2)=kF(ka_z)/2$, we obtain Eq.~\eqref{eq:momentuminteraction} of the main text.
Figure~\ref{fig:mechanism}(a) shows this interaction for $(\varepsilon,\eta)=(0.2,0)$ and $(0,0.4)$ at $a_z/a_\perp=0.6$.
For $\eta=0$, this reduces to the quasi-2D dipolar interaction of Ref.~\cite{Fischer2006}.
At the junction $(\varepsilon,\eta)=[3/(8\pi),9/(8\pi)]$, both $1-8\pi\varepsilon/3$ and $\varepsilon-\eta/3$ vanish, so $\widetilde U_\mathrm{3D}(k_x,0,k_z)=0$ identically for all $(k_x,k_z)$ and Eq.~\eqref{eq:sm-q2d-ft} gives $\widetilde U(k_x,0)=0$ for all $k_x$ regardless of the axial wavefunction.

\section*{Vortex lattice in the LLL}
Starting from the wavefunction Eq.~\eqref{eq:theta} with $\vartheta_1(z\mid\tau)=-i\sum_{j\in\mathbb Z}(-1)^j e^{i\pi\tau(j+1/2)^2+i(2j+1)z}$, we decompose the complex coordinate $\xi=X+iY$ into $X=\bm\rho\cdot\hat{\bm e}_1/b_1$ and $Y=\bm\rho\cdot\hat{\bm e}_2/b_1$, with $\hat{\bm e}_1$ along $\bm B_1$ and $\hat{\bm e}_2$ perpendicular to $\bm B_1$.
Denoting the summation indices of $\vartheta_{1}$ and $\vartheta_{1}^*$ by $j$ and $j'$, we introduce $m=j-j'$ and $p=j+j'+1$, where $m$ and $p$ have opposite parity. This constraint can be removed by the factor $[1-e^{i\pi(m+p)}]/2$, giving
\begin{align}
&|\vartheta_1(\pi\xi\mid\tau)|^2
=\sum_m(-1)^m e^{2\pi imX-\pi vm^2/2}\nonumber\\
&\quad\times\sum_p\frac{1-e^{i\pi(m+p)}}{2}
e^{-\pi vp^2/2+i\pi(um+2iY)p}.
\label{eq:theta-density-double-sum}
\end{align}
Applying Poisson summation to the index $p$, we obtain
\begin{align}
&|\vartheta_1(\pi\xi\mid\tau)|^2
=\frac1{\sqrt{2v}}\sum_{m,n}(-1)^{m+n+mn}\nonumber\\
&\quad\times e^{2\pi imX-\pi vm^2/2-\pi(n+um+2iY)^2/(2v)}.
\label{eq:theta-density-poisson}
\end{align}

The primitive reciprocal lattice vectors are $\bm K_1=(2\pi/b_1)[\hat{\bm e}_1-(u/v)\hat{\bm e}_2]$ and $\bm K_2=[2\pi/(b_1v)]\hat{\bm e}_2$.
The reciprocal lattice vector $\bm K=m\bm K_1-n\bm K_2$ satisfies $v_cK^2=4\pi^2[vm^2+(n+um)^2/v]$. Then we obtain
\begin{equation}
|\vartheta_1(\pi\xi\mid\tau)|^2
=e^{2\pi Y^2/v}\sum_{\bm K}g_{\bm K}e^{i\bm K\cdot\bm\rho},
\end{equation}
with $g_{\bm K}=(2v)^{-1/2}(-1)^{m+n+mn}e^{-v_cK^2/(8\pi)}$.
Since $|e^{\pi\xi^2/(2v)}|^2 e^{2\pi Y^2/v}=e^{\pi(X^2+Y^2)/v}=e^{\pi\rho^2/v_c}$, multiplying by the remaining factors in Eq.~\eqref{eq:theta} yields the density $|\Psi(\bm\rho)|^2=Ce^{-\rho^2/\sigma^2}\sum_{\bm K}g_{\bm K}e^{i\bm K\cdot\bm\rho}$ with $\sigma^{-2}=a_\perp^{-2}-\pi/v_c$.
Its Fourier transform is
\begin{equation}
\widetilde{|\Psi|^2}(\bm k)
=N\frac{\sum_{\bm K}\widetilde g_{\bm K}
e^{-\sigma^2|\bm k-\bm K|^2/4}}
{\sum_{\bm K}\widetilde g_{\bm K}e^{-\sigma^2K^2/4}},
\label{eq:finite_theta_density_transform}
\end{equation}
where $\widetilde g_{\bm K}=g_{\bm K}/g_{\bm 0}=(-1)^{m+n+mn}e^{-v_cK^2/(8\pi)}$.
When the cloud contains many vortices, i.e., $\sigma|\bm K|\gg1$ for all $\bm K\ne0$, the denominator reduces to unity, giving $Cg_{\bm 0}\simeq N/(\pi\sigma^2)$ and Eq.~\eqref{eq:densityseries-main} of the main text.
To evaluate the variational energy, we substitute Eq.~\eqref{eq:finite_theta_density_transform} into $E_\mathrm{int}=\frac12\int[d^2k/(2\pi)^2]\,\widetilde U(\bm k)|\widetilde{|\Psi|^2}(\bm k)|^2$ and omit the exponentially small terms with $\bm K'\ne\bm K$ to obtain Eq.~\eqref{eq:latticeenergy} of the main text.
For the transition between the vortex lattice and the squeezed band in Fig.~\ref{fig:binding}(a), we evaluate $E_\mathrm{int}$ using Eq.~\eqref{eq:finite_theta_density_transform} and compare it with the interaction energy of the squeezed band derived below.

To extract the $O(\sigma^{-3})$ correction in Eq.~\eqref{eq:cloud-radius-main}, consider the $\bm K=0$ term in Eq.~\eqref{eq:latticeenergy} and integrate over the azimuthal angle $\phi_k$.
Then we expand $F(ka_z)=1-\sqrt{2/\pi}\,ka_z+O(k^2a_z^2)$ for small $k$, and obtain the interaction
\begin{equation}
\overline{\widetilde U}(k)=\widetilde U(0)+2\pi g\varepsilon k+O(k^2).
\label{eq:sm-smallk}
\end{equation}
Integrating over $\bm k$ then yields the $O(\sigma^{-2})$ energy together with the $O(\sigma^{-3})$ correction $\sqrt{\pi/8}\,N^2g\varepsilon/\sigma^3$.
The $O(k^2)$ remainder in Eq.~\eqref{eq:sm-smallk} contributes only at order $O(\sigma^{-4})$, since $\int[d^2k/(2\pi)^2]\,k^2e^{-\sigma^2k^2/2}=1/(\pi\sigma^4)$.
For $\bm K\ne0$, the linear term in the expansion of $\widetilde U(\bm k)$ around $\bm K$ vanishes after Gaussian integration, so the broadening around $\bm K\ne0$ contributes only at $O(\sigma^{-4})$ or higher.

\section*{Squeezed band in the LLL}
For $\eta>3\varepsilon$, the spacing between density bands diverges as the stripe array approaches the self-binding threshold.
Beyond the threshold, the minimum interaction energy of well-separated bands scales as $-\sum_j N_j^2$, where $N_j$ is the particle number in the $j$th band.
At fixed total particle number $N=\sum_j N_j$, the energy is therefore minimized when all particles occupy a single band.

\begin{figure}[h!]
\centering
\includegraphics[width=0.85\columnwidth]{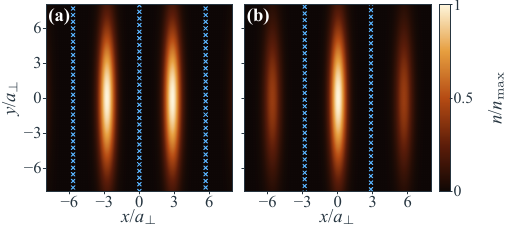}
\caption{Density profiles $n(x,y)/n_{\max}$ for (a) Eq.~\eqref{eq:theta} and (b) Eq.~\eqref{eq:sm-theta3} at $\beta=10$, $u=1/2$, $\varphi=\pi/2$, and $\sigma=6\,a_\perp$, with blue crosses marking the vortex cores.}
\label{fig:sm-theta}
\end{figure}

In Eq.~\eqref{eq:theta}, a vortex row passes through the center of the Gaussian envelope, with two equivalent density bands on either side [Fig.~\ref{fig:sm-theta}(a)].
We therefore displace the vortex lattice relative to the envelope by $(\bm B_1+\bm B_2)/2$, placing a density band at the center [Fig.~\ref{fig:sm-theta}(b)].
This displacement replaces $\vartheta_1$ by $\vartheta_3$ through the identity $\vartheta_3(z\mid\tau)=e^{iz+i\pi\tau/4}\vartheta_1(z+\pi(1+\tau)/2\mid\tau)$.
For $\varphi=\pi/2$, the resulting wavefunction reads
\begin{equation}
\Psi_3(w)=\sqrt{C_3}\,\vartheta_3(-i\pi w/b_1\mid\tau)
e^{-\frac{\pi w^2}{2v_c}-\frac{|w|^2}{2a_\perp^2}},
\label{eq:sm-theta3}
\end{equation}
where $\vartheta_3(z\mid\tau)=\sum_{j\in\mathbb Z}e^{i\pi\tau j^2+2ijz}$.

At fixed width $L\equiv\sigma$, the unit cell area $v_c=b_1^2v$ is fixed by $\pi/v_c=a_\perp^{-2}-L^{-2}$.
As $v\to\infty$ ($\beta\to\infty$), the spacing between neighboring vortex rows $b_1v=\sqrt{v_cv}$ diverges.
Using $b_1=\sqrt{v_c/v}$, we have
\begin{equation}
\vartheta_3(-i\pi w/b_1\mid\tau)
=1+\sum_{j\ne0}e^{i\pi uj^2-\pi vj^2+2\pi jw\sqrt{v/v_c}}.
\end{equation}
Since the term $-\pi vj^2$ dominates the term proportional to $\sqrt v$ at any fixed $w$, all $j\ne0$ terms are exponentially suppressed and $\vartheta_3\to1$.
After normalization, Eq.~\eqref{eq:sm-theta3} reduces to the squeezed LLL wavefunction Eq.~\eqref{eq:squeezed-cloud} of the main text.

The quasi-1D interaction in momentum space and the interaction energy Eq.~\eqref{eq:interaction-functional} are given by
\begin{align}
\widetilde U_\mathrm{1D}(k_y)&=\int\frac{dk_x}{2\pi}\,\widetilde U(k_x,k_y)\,|\tilde n_x(k_x)|^2,
\label{eq:sm-u1d-ft}\\
E_\mathrm{int}&=\frac{N^2}{2}\int\frac{dk_y}{2\pi}\,\widetilde U_\mathrm{1D}(k_y)\,|\tilde n_y(k_y)|^2,
\label{eq:finite-cloud-energy}
\end{align}
where $\tilde n_x(k_x)=e^{-\sigma_x^2k_x^2/4}$ and $\tilde n_y(k_y)=e^{-L^2k_y^2/4}$.
Equation~\eqref{eq:finite-cloud-energy} is minimized over $L$ and compared directly with the full variational energy of the vortex lattice.

Near the self-binding threshold $L\gg a_\perp$, the transverse width approaches $\sigma_x=a_\perp/\sqrt2$. Substituting Eqs.~\eqref{eq:sm-q2d-ft} and~\eqref{eq:sm-u3d} at $k_y=0$ into Eq.~\eqref{eq:sm-u1d-ft} gives the zero-momentum coupling,
\begin{align}
g_\mathrm{1D}={}&g\int\frac{dk_x\,dk_z}{(2\pi)^2}\,e^{-a_\perp^2k_x^2/4-a_z^2k_z^2/2}\nonumber\\
&\times\left[1-\frac{8\pi}{3}\varepsilon+4\pi\frac{k_x^2}{k_x^2+k_z^2}\!\left(\varepsilon-\frac{\eta}{3}\right)\right].
\label{eq:sm-g1d-integral}
\end{align}
Evaluating it in polar coordinates directly gives Eq.~\eqref{eq:line-coupling}.

The leading logarithmic correction at small $|k_y|$ comes from the momentum range $|k_y|\ll|k_x|\ll a_\perp^{-1}$, where $F(ka_z)\simeq1$ and $|\tilde n_x(k_x)|^2\simeq1$.
Expanding Eq.~\eqref{eq:momentuminteraction} to leading order in $k_y$ gives
\begin{equation}
\widetilde U(k_x,k_y)
\simeq \widetilde U(k_x,0) + \pi  g(\varepsilon+\eta)\frac{k_y^2}{|k_x|}.
\end{equation}
Substituting into Eq.~\eqref{eq:sm-u1d-ft}, we obtain Eq.~\eqref{eq:u1d-smallky} of the main text, up to the correction of order $O(k_y^2)$.

\section*{Gross--Pitaevskii simulations}

At $\Omega=\omega$, we solved the quasi-2D GPE in imaginary time $t$,
\begin{equation*}
-\hbar\partial_t\Psi=(H_0+\Phi)\Psi,\qquad
\widetilde\Phi(\bm k)=\widetilde U(\bm k)\widetilde n(\bm k),
\end{equation*}
where $n=|\Psi|^2$ and $\widetilde U$ is given by Eq.~\eqref{eq:momentuminteraction}.
We initialized the lattice and band calculations with Eqs.~\eqref{eq:theta} and~\eqref{eq:squeezed-cloud}, respectively.
We used a second-order split-step Fourier method with grid spacing $a_\perp/12$ and restored the normalization $\int d^2\rho\,|\Psi|^2=N$ after each step.

We allowed Landau-level mixing during the evolution and projected only the final states onto the LLL of $H_0$ to obtain the LLL fraction $P_0$.
For the three states in Fig.~\ref{fig:binding}(a), $\Gamma=3$ and $1-P_0<6\times10^{-7}$.
Each inset shows a $28a_\perp\times28a_\perp$ region with the density scaled from zero (dark) to its peak value (bright).
For Fig.~\ref{fig:gpe-scaling}(b), we used $\nu_0=\pi a_\perp^2N_c/A_c$, where $N_c$ and $A_c$ are the particle number and area of the Wigner--Seitz cell of the vortex nearest the cloud center.

For reference, the parameters of Fig.~\ref{fig:gpe-scaling} ($\varepsilon\simeq0.1676$, $\eta=0$, $a_s\simeq2000\,a_0$) correspond to NaCs molecules under dual microwave shielding at $\Omega_\sigma=\Omega_\pi=\Delta_\pi=2\pi\times10$~MHz and $\Delta_\sigma/(2\pi)=5.30$~MHz~\cite{Karman2025}.
In a trap with $(\omega,\omega_z)=2\pi\times(9,25)$~Hz, $N=2000$--$3000$ molecules yield $\Gamma\simeq660$--$990$ and $\nu_0\simeq11$--$21$, while a weaker trap with $(\omega,\omega_z)=2\pi\times(1.8,5)$~Hz gives $\Gamma\simeq290$--$880$ and $\nu_0\simeq9$--$40$ for $N=2000$--$6000$.
\end{document}